 \documentclass[smallabstract,smallcaptions]{dccpaper}

\usepackage{epsfig}
\usepackage{amsmath}
\usepackage{amssymb}
\usepackage{color}
\usepackage{url}
\usepackage{pgfplots}
\usepackage{amsmath,amssymb,amsfonts}
\usepackage{algorithmic}
\usepackage{graphicx}
\usepackage{array}
\usepackage{textcomp}
\usepackage{xcolor}
\usepackage{tikz}
\usepackage{tkz-graph}
\usepackage{multicol}
\usepackage{booktabs}
\usepackage{multirow}
\usepackage[table]{xcolor}
\usepackage{tabularx,xcolor}
\usepackage{placeins}
\usepackage{cite}

\newlength{\figurewidth}
\newlength{\smallfigurewidth}
\newcommand{\vxv}[2]{$#1\!\times\!#2$}

\definecolor{bluishgray}{RGB}{50,50,70}
\definecolor{darkbluishgray}{RGB}{40,40,60}

\definecolor{lightbluishgray}{RGB}{80,50,120}
\definecolor{bluishgreen}{RGB}{80,120,50}
\definecolor{darkhgreen}{RGB}{30,70,10}

\definecolor{redish}{RGB}{180,50,80}
\definecolor{bluish}{RGB}{80,80,120}

\definecolor{pink_heatmap}{RGB}{196,112,112}

\definecolor{yellow_heatmap}{RGB}{240,235,179}
\definecolor{yellow_heatmap_light}{RGB}{250,245,189}
\definecolor{blue_corr_1}{RGB}{10,100,200}

\definecolor{blue_corr_1_45_pink_heatmap}{RGB}{108,105,160}

\def\testnext#1#2{#1\ifx-#2\color{green!40!black}\else\ifcat#20\color{red!30!black}\else\fi\fi#2}

\begin{document}

\title
{\large
\textbf{Non-Rectangular Residual Coding with Shape-Adaptive Orthogonal Transforms in AV1}
}

\author{%
Priyanka Das, Tim Classen, Jan Schneider and Mathias Wien\\[0.5em]
{\small\begin{minipage}{\linewidth}\begin{center}
\begin{tabular}{ccc}
$^{\ast}$Lehrstuhl für Bildgebung und Bildverarbeitung,
RWTH Aachen University && \\
\url{{priyanka.das,tim.classen,jan.schneider,mathias.wien}@lfb.rwth-aachen.de} &&
\end{tabular}
\end{center}\end{minipage}}
}

\maketitle
\thispagestyle{empty}
\begin{abstract}
Wedge mode in AV1 applies non-rectangular (NR) partitioning to a block to combine inter-intra or inter-inter prediction with a smooth boundary, followed by a regular rectangular block transformation (TX). The availability of NR transformation as a possible residual coding option in the codec is necessary to support complete NR block processing. Recently, Shape-Adaptive DCT (SADCT) has shown improvement as a possible transformation option in AV1. On the other hand, in a recent study, the Graph Fourier Transform (GFT) was shown to encode NR residuals efficiently in an experimental setup. This paper investigates three aspects of NR TX coding using these two shape-adaptive orthogonal TXs for residuals coding of wedge-mode blocks in AV1. First, this paper integrates GFTs derived from NR-shape graphs under the assumption of unit correlation between neighbouring pixels into AV1 as an NR TX coding option. A BD-rate gain of -0.03\% is achieved in Random Access (RA) and -0.05\% in Lowdelay (LD) configuration. Second, several entropy coding improvements are applied to the SADCT-based NR TX coding scheme, achieving a -0.04\% BD-rate gain in RA and a -0.10\% gain in LD. Third, a comparison between GFT and SADCT has been presented in terms of decoding time, transform usage, and differences in PSNR and bitrate.
\end{abstract}
\section{Introduction}
\label{sec:intro}
Transformation (TX) has served as the core building block of almost all classical block-based image and video compression schemes since H.261 \cite{ITUTH261}. When used for compression, an efficient TX provides a highly energy-compact representation that is more tolerant of quantization loss and requires a lower transmission bitrate. Beyond the classic Discrete Cosine Transform (DCT), modern codecs (e.g., \cite{9363937}, \cite{9503377}) employ a variety of rectangular TXs, such as Discrete Sine Transforms (DSTs), Wavelet transforms, Lapped transforms, learned transforms, and non-separable secondary transforms. The development of MPEG-4 \cite{MPEG4} led to an array of TX techniques to encode arbitrarily-shaped signals \cite{350781, 678616, 744271, Gilge1989, 344933, 413280, EI1998, 894284, li2000shape}. Notably, the Shape-adaptive Discrete Cosine Transformation (SADCT) \cite{678616} and Low Pass Extrapolation (LPE) \cite{744271} were adopted into the MPEG-4 visual standard. Another popular class of TXs, based on Graph theory \cite{ortega2022introduction}, provides the flexibility to adapt to any shape. Graph Fourier Transform (GFT) has demonstrated potential in compressing point-cloud attribute\cite{7025414} data and piecewise smooth data\cite{6975156}. GFT as a rectangular TX is studied in the domain of video coding in \cite{7126941,pakiyarajah2025joint,egilmez2016gbst,9210162,9190876,10889896,fernandez2025int}.\\
Recent video codecs have incorporated non-rectangular (NR) partitioning to combine prediction signals that are better adapted to object shape. This tool is called wedge mode in AV1 \cite{9363937} and GEO mode in VVC \cite{9503377}. The prediction signals are blended smoothly at the partition boundary to avoid unwanted artifacts. However, only rectangular TX is part of the codec; this increases the risk of artifacts from each region spreading through the whole block. Making an NR TX available would mitigate such issues and enable complete NR block processing. A basic implementation of NR TX coding using SADCT along with the geometric partition was proposed for HEVC \cite{8456238}. Non-rectangular TX coding in  AV1 using SADCT has been presented in \cite{sadctdas2026}. That work discussed several design aspects and choices for integrating SADCT into the reference software. More recently, two other methods were proposed in the literature \cite{9191301, gftdas2026} to encode such NR residuals in an experimental setup. The GFT-based TX \cite{gftdas2026} using a grid graph with edge-weight $=1$ demonstrated consistent gains over Extension using Orthogonal Matching Pursuit method ($\text{Ext}_\text{OMP}$) \cite{9191301} and SADCT in this setup. This version of GFT does not adapt to signal statistics, but rather assumes a signal model where the neighboring pixels are highly correlated. This is also an assumption underlying well-established sinusoidal TXs. Theoretically, this kind of GFT has the potential to achieve compression efficiency comparable to the DCT while accommodating arbitrary shapes.\\
This paper presents a coding scheme to integrate this GFT-based TX into the AV1 codec for wedge mode. The basis vectors for the 36 unique NR shapes are precalculated and stored. They do not need to be calculated every time a signal is transformed. The only complexity overhead of this method over SADCT is due to the separability of SADCT. In addition, the entropy coding scheme for SADCT-based NR transform coding presented in \cite{sadctdas2026} is improved. Both methods are compared within an actual coding scheme, where several performance aspects are investigated, including relative bitrate and PSNR, decoding complexity, NR TX usage, and the number of wedge blocks.
\section{Related work}
\label{sec:Relatedwork}
\subsection{Transformation of arbitrarily shaped signal}\label{sec:NRTX}
The arbitrary-shaped signal TXs either reshape the signal so that a rectangular TX can be used, or design a shape-adaptive TX. The methods of the first category require little change at the decoder since they can use the regular transform. These methods find an extension signal such that the rate is minimized. However, since they require transmitting TX coefficients of the whole block, they may not be efficient in a real coding scheme. Projection Onto Convex Sets (POCS) \cite{413280}, Extension Interpolation (EI) \cite{EI1998}, LPE \cite{744271}, Smart padding \cite{894284}, and $\text{Ext}_\text{OMP}$ \cite{9191301} belong to this class.\\
Second-category methods construct new TX bases that generate the same number of TX coefficients as the NR signal. Examples of these are Gilge shape-adaptive DCT \cite{Gilge1989}, Successive Approximation \cite{344933},  SADCT \cite{678616,350781}, Shape-adaptive discrete wavelet transforms \cite{li2000shape}, Shape Adaptive KLT \cite{401104}, and GFT for Non-rectangular Residuals \cite{gftdas2026}. All methods except Successive Approximation have orthogonal bases. SADCT is the only method that is separable by design.\\ 
\subsection{Wedge mode in AV1}\label{sec:wedgeAV1}
AV1 has $16$ wedge modes that split a rectangular block into two NR blocks. Wedge mode is applicable to blocks with sizes between \vxv{8}{8} and \vxv{32}{32}. A pair of masks for each of these cases is used to combine two prediction signals, either inter-inter or inter-intra. The masks are constructed such that the boundary region is influenced by both prediction signals, providing a smooth transition to avoid artifacts.
\subsection{Entropy Coding of TX Coefficients in AV1}\label{sec:entropycdoingAV1}
First, a skip flag is signalled for each TX block. If the block is not skipped, AV1 vectorizes the 2D quantized coefficients by employing a scan that depends on TX: a zig-zag scan for 2D TX, a vertical scan for horizontal TX, and a horizontal scan for vertical TX. The end-of-block (EOB) position of this vector and the quantized coefficients (LEVEL) are encoded with M-ary arithmetic coding. The used probability models are separated by color channel and block size. The LEVELs are coded using a level-map approach \cite{9363937}; each LEVEL is decomposed into $4$ parts: sign bit, base range (BR), low range (LR), and high range. The probability models used to encode the LEVELs are also separated based on region in the block. To encode a LEVEL, the magnitudes in the bottom-right neighborhood are used to select the probability model. Five and three neighbors are used to encode a BR and an LR symbol, respectively. The exact positions of the neighbors vary with the scan order.
\subsection{Non-rectangular Transform coding in AV1 using SADCT}\label{sec:sadct}
This is the first implementation that enables NR TX coding in AV1. It is described in detail since the method is improved and used as a basis for analysis in this paper. SADCT is a shape-adaptive separable transform that generates the same number of TX coefficients as the number of samples in the signal. It applies two successive one-dimensional DCTs, one along each spatial direction. Typically, the samples are shifted before each 1D DCT to align them with the top or left boundary. In \cite{sadctdas2026}, this method is used to enable non-rectangular transform coding for the residuals generated by wedge mode in AV1. The non-rectangular residuals from wedge mode are flipped horizontally, vertically, or both, so that the signal samples or the intermediate TX coefficient is aligned with the top and left boundaries. Thus, the shifting steps can be circumvented, preserving the neighborhood relationships between samples.\\
The paper first introduced a scheme called $\text{NTx}$, which allows four TX options for each residual block. These options are: (1) DCT, (2\&3) SADCT on either NR region with skip TX on the other, and (4) SADCT is applied on both regions. The quantized TX coefficients from the NR blocks are vectorized using a zig-zag scan corresponding to the bounding box, retaining only positions within the NR region. The resulting vector is then mapped to consecutive positions for the bounding box. Coefficients from both regions are coded separately using the same design as regular coefficients. However, separate probability models are used for the SADCT case. They are initialized with the same values as those of regular TX. Since the signalling cost limited the potential of the method, the paper analyzed TX option usage across different encoding parameters. Based on this analysis, 6 different schemes $\text{NTx}_{\text{s}_{i}}$ were proposed. $\text{NTx}_{\text{s}_{6}}$ achieved the overall best result using a switch between $\text{NTx}_{\text{s}_{3}}$ (best among $\text{NTx}_{\text{s}_{1-3}}$) and $\text{NTx}_{\text{s}_{5}}$ (best among $\text{NTx}_{\text{s}_{5-6}}$).
\subsection{Graph Construction and GFT}
The GFTs for an image signal are obtained by first generating a graph whose nodes correspond to the pixel locations. The edge weights connecting the nodes typically reflect the similarity between those pixels. A widely used representation of image data is a grid graph, where only the horizontal or vertical neighboring nodes are connected. Additionally, the diagonal nodes may also be connected to capture correlation between diagonal nodes. A graph Laplacian ($\mathbf{L}$), which approximates the variation of the signal, is formulated using the diagonal and adjacency matrix. The GFT bases are the eigenvectors of $\mathbf{L}$. The edge weights may be learned from a dataset such that $\mathbf{L}$ reflects the signal statistics, or they may be set to $1$ to model a Gaussian process instead. The GFTs of a path graph with edge weight $1$ converge to the sinusoid family of TXs, which is the optimum TX for such a process. If some pixels at certain positions in the data are very dissimilar to their neighbors, employing a self-loop with appropriate weight models such a property. E.g., the DCT path graph has no self-loops, so its smallest-eigenvalue eigenvector is a constant (DC) signal. The DST-VI graph includes a left-boundary self-loop, making its lowest-eigenvalue eigenvector non-DC, with the first pixel distinct from the rest.\\
\subsection{GFT as NR TX}
In \cite{gftdas2026}, three graph structures are evaluated as alternative TX methods to encode NR residuals. These graphs are: ($1$) Grid-graph with edge weight $1$, ($2$) $8$-nbd graph\textemdash in addition to the grid-graph, the diagonal nodes are connected with edge weight $\frac{1}{\sqrt{2}}$, ($3$) Grid-graph with self-loops on all nodes on the top-left boundary, using weights $\frac{1}{2}$, $1$ and $2$. The corresponding GFTs are compared to SADCT. In the experimental setup, the rate is calculated using a CABAC interface \cite{blaser2018adaptive}. The results demonstrated that the grid-graph without any self-loops performs consistently better than most other graph variations. The grid-graph with self-loops at the top-left boundary with $\frac{1}{2}$ weights yields a marginal improvement in a few cases.
\begin{figure}[t]
\centering
\begin{minipage}[t]{0.48\linewidth}
  \vspace{.7cm}
  \resizebox{0.2\linewidth}{!}{%
 %
  }
  \par\smallskip
  {\raggedright
    \textbf{(a)} NR blocks (left) are mapped to
    a unique shape (middle) via $\mathcal{O}$ and it's graph (right)
    \par
  }

  \medskip
  \vspace{0pt}
  \centering
  \resizebox{\linewidth}{!}{%
%
 %
  }
  \par\smallskip
  {\raggedright
    \textbf{(c)} Pipeline for transforming wedge-block residuals.
    \par
  }
\end{minipage}\hfill
\begin{minipage}[t]{0.48\linewidth}
   \vspace{4pt}
  \resizebox{\linewidth}{!}{%

\tikzstyle{dstfig}=[scale=0.07]

\def\Pix{
  +(-0.5,-0.5) rectangle +(0.5,0.5);
}
%
  }
  \par\smallskip
  {\raggedright
    \textbf{(b)} The GFT bases for the graph in \textbf{(a)},
    arranged row-wise. 
    \par
  }
\end{minipage}

\caption{Example of GFT bases and the TX pipeline used for a set of NR blocks}
\label{fig:all_fig}
\end{figure} \section{GFT integration in AV1 for wedge blocks}
\subsection{Unique NR shapes and Signal preparation}
The 16 wedge modes in AV1 generate $288$ blocks, out of which $216$ are NR blocks and the remaining $72$ are rectangular. However, by applying mirroring and transposition, there are only $36$ unique shapes ($\mathcal{S}$), of which $14$ are rectangular and $22$ are non-rectangular. In this work, the blocks in $\mathcal{S}$ are chosen to be positioned in the top-left corner. For each of the original $288$ blocks, a triple of vertical flip, horizontal flip, or transposition operations is stored in a binary matrix $\mathcal{O}$ of dimension \vxv{288}{3}. By applying $\mathcal{O}$, the NR block is mapped to a unique shape in $\mathcal{S}$. Fig.~\ref{fig:all_fig}-\textbf{a} illustrates one such example where $8$ NR blocks are mapped to one unique NR shape.
The residuals from the wedge mode are separated at the boundary into two NR blocks of residuals. The corresponding operations from $\mathcal{O}$ are applied to these two residuals to map them to a unique shape from $\mathcal{S}$. An example of this is demonstrated in the left part of Fig.~\ref{fig:all_fig}-\textbf{c}.\\
\subsection{Residual Block Transformation} \label{sec:TXmethod}
The non-separable GFT bases derived using grid graphs for the 22 unique non-rectangular shapes in $\mathcal{S}$ are pre-calculated and stored in the reference software. A set of separable GFTs that converge to 1-D DCT is also stored for the $14$ rectangular blocks. This may be beneficial because the spatial relationships among coefficients are compatible with the existing entropy coding design. Each set of GFT bases is then used to transform every NR block that can be mapped onto its corresponding unique shape. Fig.~\ref{fig:all_fig}-\textbf{b} showcases one such set of GFT bases for the graph in Fig.~\ref{fig:all_fig}-\textbf{a}; the eight NR blocks displayed in the figure are transformed using these bases. Fig.~\ref{fig:all_fig} depicts the TX pipeline for the residuals of a wedge block. After the NR blocks are separated, mapped to $\mathcal{S}$ and transformed, the rate-distortion cost is calculated for the four available TX options, similar to those employed in \cite{sadctdas2026}: $\text{GFT}_\text{w}$,$\text{GFT}_{1}$, $\text{GFT}_{2}$ and DCT. The scheme is called $\text{NTx}_{\text{gft}}$.
\subsection{Entropy Coding}\label{sec:Entropycoding}
The following list describes the main aspects of entropy coding in $\text{NTx}_{\text{gft}}$.\\
\textbf{Scan}: The GFT coefficients are ordered such that their magnitudes are expected to decrease along the coefficient vector. They are placed using a horizontal scan, which defines the coding order.\\
\textbf{Context for LR and BR symbols}: Context selection for LR and BR symbols uses the magnitudes of the previous $5$ and $3$ coefficients in the scan, respectively. However, the correlation between these coefficients and the current coefficient is likely to differ from that of the vertical and horizontal neighbors used for sinusoidal transforms. Nevertheless, the mapping from neighborhood magnitudes to contexts and its dependence on the region remain unchanged. The probability models are separated according to the number of basis functions in each set, which equals the number of pixels in an NR region, rather than the block size. They are initialized and trained once.\\
\textbf{EOB group}: The EOB index for each block is expected to depend on the number of samples (equal to the number of basis functions) rather than the size of the bounding box encompassing the NR region. Therefore, the probability models for the EOB group are restructured and separated according to the number of samples.\\
\textbf{DC sign flag and skip flag}: The statistics of these symbols are expected to be similar to regular TX. Sharing their probability models with regular TX coding allows adaptation to the video content, since wedge blocks alone may be too infrequent for sufficient local adaptation.
\newcolumntype{R}{>{\testnext}r<{}}
\newcolumntype{B}{>{\bfseries\testnext}r<{}}
\begin{table}[!htbp]
  \centering
  \small
  \caption{PSNR Y BD-rate in AVM research-v2.0.0 (SADCT)} \label{tab:diffconfig}
  \setlength{\tabcolsep}{2.8pt}
    \renewcommand{\arraystretch}{0.95}
\begin{tabular}{>{\bfseries}lRB|Bc|RB|RB|RB}
\toprule
Class
& $\text{NTx}$
& $\text{NTx}_{\text{s}}$
& $\text{NTx}_{\text{gft}}$
& $\rho$
& $\text{NTx}_{\text{s}_3}$
& $\text{NTx}_{\text{s}_3}^{\mathrm{i}}$
& $\text{NTx}_{\text{s}_5}$
& $\text{NTx}_{\text{s}_5}^{\mathrm{i}}$
& $\text{NTx}_{\text{s}_6}$
& $\text{NTx}_{\text{s}_6}^{\mathrm{i}}$ \\
\midrule
\multicolumn{11}{c}{\textbf{RA}} \\
\midrule
A1\_cropped &  0.01 & -0.06 & -0.05 & 1.05 & -0.07 & -0.09 & -0.05 & -0.03 & -0.05 & -0.09 \\
A2\_cropped & -0.01 & -0.06 & -0.01 & 1.03 & -0.03 & -0.05 & -0.01 & -0.02 & -0.02 & -0.03 \\
A3 & -0.01 & -0.05 & -0.01 & 1.03 & -0.04 & -0.06 & -0.03 & -0.03 & -0.04 & -0.05 \\
A4 & -0.01 & -0.01 & -0.04 & 1.04 & -0.04 &  0.02 &  0.02 & -0.06 & -0.10 & -0.04 \\
A5 &  0.05 & -0.04 & -0.08 & 1.04 &  0.02 & -0.03 & -0.05 & -0.05 & -0.05 & -0.01 \\
B1\_cropped & -0.04 & -0.03 & -0.01 & 1.04 & -0.01 & -0.03 & -0.02 & -0.04 & -0.01 & -0.04 \\
\midrule
\textbf{Avg}
& -0.01
& \textbf{\textcolor{green!40!black}{-0.04}}
& \textbf{\textcolor{green!40!black}{-0.03}}
& \textbf{1.04}
& -0.03
& \textbf{\textcolor{green!40!black}{-0.04}}
& -0.02
& \textbf{\textcolor{green!40!black}{-0.03}}
& -0.04
& \textbf{\textcolor{green!40!black}{-0.04}} \\
\midrule
\multicolumn{11}{c}{\textbf{LD}} \\
\midrule
A2\_cropped & -0.01 & -0.08 & -0.01 & 1.03 & -0.04 & -0.03 & -0.02 & -0.04 & -0.03 & -0.04 \\
A3 & -0.04 & -0.09 & -0.06 & 1.03 & -0.01 & -0.06 &  0.01 & -0.08 &  0.00 & -0.07 \\
A4 & -0.04 & -0.18 & -0.01 & 1.01 & -0.14 & -0.10 & -0.07 & -0.15 & -0.16 & -0.16 \\
A5 & -0.10 & -0.05 & -0.23 & 1.03 & -0.03 & -0.12 & -0.09 & -0.06 & -0.06 & -0.07 \\
B1\_cropped & -0.04 & -0.11 & -0.07 & 1.03 & -0.07 & -0.05 & -0.06 & -0.04 & -0.08 & -0.07 \\
\midrule
\textbf{Avg}
& -0.03
& \textbf{\textcolor{green!40!black}{-0.10}}
& \textbf{\textcolor{green!40!black}{-0.05}}
& \textbf{1.03}
& -0.03
& \textbf{\textcolor{green!40!black}{-0.05}}
& -0.03
& \textbf{\textcolor{green!40!black}{-0.06}}
& -0.05
& \textbf{\textcolor{green!40!black}{-0.07}} \\
\bottomrule
\end{tabular}
\end{table}
\section{Improvement of SADCT}
The following improvements are applied to the SADCT-based method \cite{sadctdas2026}.\\
\textbf{Scan and Neighborhood}: The reordering of the coefficients described in \ref{sec:sadct} follows an optimal coding order based on their expected magnitudes. This reordering makes non-adjacent coefficients neighbors, disrupting the spatial relationships of the original neighborhood. The design is updated to retain this coding order while selecting more appropriate neighbors for context selection.\\
\textbf{EOB group}, \textbf{DC sign flag and skip flag}: The designs described in \ref{sec:Entropycoding} are also applied for SADCT coefficients.\\
These modifications are applied to schemes $\text{NTx}$, $\text{NTx}_{\text{s}_{3,5,6}}$ from \cite{sadctdas2026}, the resulting schemes are called $\text{NTx}_{\text{s}}$ and $\text{NTx}^{i}_{\text{s}_{3,5,6}}$.
\section{Experiments and Results}
\subsection{Experimental Configuration}
All methods are integrated into the AVM research-v2.0.0 \cite{AVMcode}, and the AOM Common Testing Conditions (CTC) v3 \cite{AVMcommon} were used to conduct experiments. The anchor has been modified to use only the AV1 tools. On top of this, DCT is the only available TX for the wedge mode blocks, and the TX-partitioning for these blocks is also disabled. For simulation time reduction, the high-resolution sequence of  $\mathrm{A}_{1,2}$ and $\mathrm{B}_{1,\mathrm{syn}}$ classes are cropped in the center to \vxv{768}{768} pixels and they are referred as $\tilde{\mathrm{A}}_{1,2}$, $\tilde{\mathrm{B}}_{1,\mathrm{syn}}$. Each sequence is encoded for 130 frames at six CTC QPs.\\
\begin{table}[t]
    \centering
    \caption{GFT and SADCT comparison}
    \label{tab:three-images}
    \setlength{\tabcolsep}{0pt}
    \renewcommand{\arraystretch}{0.8}
    \setlength{\extrarowheight}{0pt}
    \setlength{\smallfigurewidth}{\dimexpr(\linewidth-4mm)/3\relax}

    \begin{tabular}{
        *{3}{>{\centering\arraybackslash}m{\smallfigurewidth}}
        >{\centering\arraybackslash}m{4mm}
    }
         \raisebox{.2mm}{\hspace*{-.5mm}\includegraphics[width=.9\linewidth]{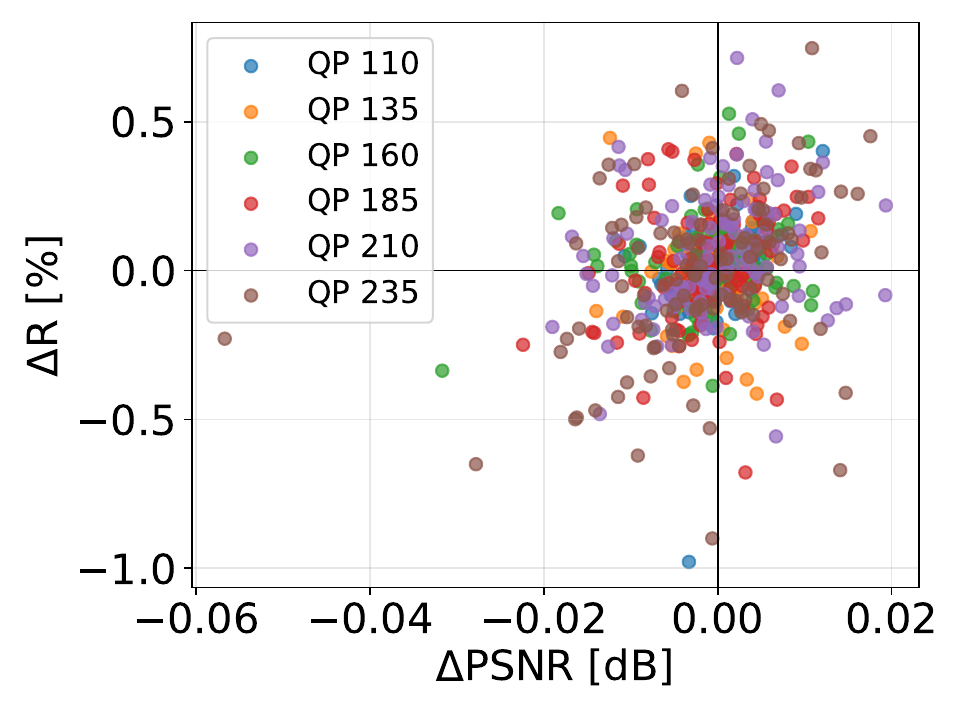}}
        &
       \raisebox{-2.4mm}{ %
\begin{tikzpicture}[scale=1]
    \begin{axis}[
        width=\linewidth,
        height=0.85\linewidth,
        symbolic x coords={
            8x8,8x16,16x8,8x32,32x8,
            16x16,16x32,32x16,32x32
        },
        xtick=data,
        xticklabels={
            $8{\times}8$,
            $8{\times}16$,
            $16{\times}8$,
            $8{\times}32$,
            $32{\times}8$,
            $16{\times}16$,
            $16{\times}32$,
            $32{\times}16$,
            $32{\times}32$
        },
        enlarge x limits=0.05,
        ymin=60, ymax=76,
        ytick={60,64,68,72,76},
        tick label style={font=\tiny},
        xticklabel style={
            rotate=60,
            anchor=east,
            font=\tiny
        },
        label style={font=\scriptsize},
        xlabel near ticks,
        xlabel style={inner sep=1pt},
        ylabel near ticks,
        ylabel style={
            font=\tiny,
            at={(yticklabel cs:0.5)},
            anchor=near ticklabel,
            inner sep=0pt,
            outer sep=0pt
        },
        grid=major,
        grid style={gray!25},
        legend style={
            at={(0.97,0.97)},
            anchor=north east,
            font=\tiny,
            draw=none,
            fill=white,
            inner sep=1pt,
            row sep=-2pt
        },
        legend cell align=left,
    ]

        \addplot[
            pink_heatmap,
            line width=2pt,
            mark=square*,
            mark size=1.2pt
        ] coordinates {
            (8x8,62.2332)
            (8x16,62.5348)
            (16x8,61.8290)
            (8x32,72.7018)
            (32x8,72.3238)
            (16x16,64.2830)
            (16x32,64.3101)
            (32x16,62.1131)
            (32x32,61.9388)
        };
        \addplot[
            blue_corr_1_45_pink_heatmap,
            line width=2pt,
            mark=*,
            mark size=1.2pt
        ] coordinates {
            (8x8,63.0684)
            (8x16,62.0312)
            (16x8,63.6667)
            (8x32,70.0243)
            (32x8,72.3649)
            (16x16,65.3831)
            (16x32,66.3574)
            (32x16,66.4874)
            (32x32,66.0436)
        };
    \end{axis}
\end{tikzpicture} %
}
        &
        \raisebox{.9mm}{%
\begin{tikzpicture}[scale=1]
    \begin{axis}[
        width=\linewidth,
        height=0.85\linewidth,
        xmin=105, xmax=240,
        ymin=60, ymax=67,
        xtick={110,135,160,185,210,235},
        ytick={60,62,64,66},
        tick label style={font=\tiny},
        label style={font=\scriptsize},
        grid=major,
        grid style={gray!25},
        legend style={
            at={(0.03,0.97)},
            anchor=north west,
            font=\tiny,
            draw=none,
            fill=white,
            inner sep=1pt,
            row sep=-2pt
        },
        legend cell align=left,
    ]
        \addplot[
            blue_corr_1_45_pink_heatmap,
            line width=2pt,
            mark=*,
            mark size=1.2pt
        ] coordinates {
            (110,61.9155)
            (135,63.6833)
            (160,64.8191)
            (185,65.2090)
            (210,65.4914)
            (235,65.4415)
        };

        \addplot[
            pink_heatmap,
            line width=2pt,
            mark=square*,
            mark size=1.2pt
        ] coordinates {
            (110,61.0070)
            (135,62.8628)
            (160,64.2195)
            (185,64.4481)
            (210,64.1684)
            (235,63.0316)
        };
    \end{axis}
\end{tikzpicture} %
}
        &
        \raisebox{2.5mm}{\hspace*{-.7cm}\rotatebox{90}{\small NR TX usage (\%)}}
        \\[-1mm]
        \multirow{2}{=}{\centering
            \textbf{a. }Sequence-wise $\Delta \text{PSNR}$  vs. $\Delta R$
            for GFT relative to SADCT
        }
        & Block-size
        & QP
        &
        \\[.3mm]
        & \multicolumn{2}{
          @{\hspace{6mm}}
            >{\centering\arraybackslash}
            p{\dimexpr2\smallfigurewidth-3mm\relax}
        }{%
            \hspace*{2mm}\textbf{b. }NR TX percentage for wedge-block:
            GFT vs SADCT over the entire CTC \mbox{(%
    \tikz[baseline=-0.5ex]{
        \draw[blue_corr_1_45_pink_heatmap,
            line width=2pt] (0,0) -- (0.4,0);
        \fill[blue_corr_1_45_pink_heatmap] (0.2,0) circle[radius=2pt];
    }\,GFT;\quad
    \tikz[baseline=-0.5ex]{
        \draw[pink_heatmap,
            line width=2pt]
            (0,0) -- (0.4,0);
        \fill[pink_heatmap]
            ([xshift=-1.2pt,yshift=-1.2pt]0.2,0)
            rectangle
            ([xshift=1.2pt,yshift=1.2pt]0.2,0);
    }\,SADCT%
)}
        }
        &
        \\
    \end{tabular}
\end{table}
\begin{table}[!t]
  \centering
  \setlength{\tabcolsep}{2.8pt} 
  \renewcommand{\arraystretch}{0.95}
  \caption{Statistics for class $\mathrm{A}_3$ in LD} \label{tab:A3LD}
  \small
\begin{tabular}{lRR|rr|rr}
\toprule
& \multicolumn{2}{r}{BD-rate} & \multicolumn{2}{c}{\%}& \multicolumn{2}{c}{$\#_{\text{wedge}}$} \\
\cmidrule(lr){2-3}\cmidrule(lr){4-5}\cmidrule(lr){6-7}
\textbf{seq} & gft & sadct & gft & sadct & gft & sadct \\
\midrule
ControlledBurn & -0.04 & -0.12 & 63 & 60 & 20672 & 19055 \\
DrivingPOV & -0.04 & -0.15 & 74 & 73 & 16275 & 16097 \\
Johnny & -0.22 & -0.10 & 68 & 66 & 2495 & 2394 \\
KristenAndSara & -0.13 & -0.27 & 66 & 60 & 3172 & 3079 \\
RollerCoaster & 0.22 & 0.11 & 60 & 62 & 23107 & 23838 \\
Vidyo3 & -0.09 & -0.04 & 60 & 56 & 5807 & 5624 \\
Vidyo4 & -0.17 & -0.17 & 65 & 62 & 6819 & 6496 \\
WestWindEasy & -0.02 & -0.01 & 60 & 61 & 46426 & 47471 \\
\bottomrule
\end{tabular}
\end{table}
\subsection{Results}
Table \ref{tab:diffconfig} presents the PSNR Y BD-rate for $\text{NTx}_{\text{gft}}$, $\text{NTx}_{\text{s}}$, $\text{NTx}_{\text{s}_{3,5,6}}$, along with results from \cite{sadctdas2026} for comparison. Both the $\text{NTx}_{\text{gft}}$ and $\text{NTx}_{\text{s}}$ provide consistent gains across all classes. The improvements are particularly significant for LD configuration, which may be attributed to its higher wedge-mode usage. The column $\rho=\frac{\tau_{\text{gft}}}{\tau_{\text{s}}}$ reports the decoding-time ratio of GFT to SADCT. The computational overhead of GFT compared with SADCT originates from the non-separable nature of GFT, whereas SADCT is separable. The signalling reduction schemes perform better than in the previous work; however, with improved entropy coding, they no longer provide an additional advantage over the regular scheme.\\
Table \ref{tab:A3LD} showcases sequence-wise BD-rate savings, NR TX usage for a wedge mode and the number of wedge blocks observed for class $\mathrm{A}_{3}$ in LD configuration. NR TX usage is the percentage of wedge blocks selecting one of the three NR TX options instead of DCT. The number of wedge blocks is similar for both transforms, with slightly higher counts for GFT in most sequences. Fig.~\ref{tab:three-images}-\textbf{a} presents the sequence-wise PSNR gains ($\Delta \text{PSNR}=\text{PSNR}_{\text{GFT}}-\text{PSNR}_{\text{SADCT}}$) and bitrate savings ($\Delta R=\dfrac{R_{\text{GFT}}-R_{\text{SADCT}}}{R_{\text{SADCT}}}\times 100$) of GFT relative to SADCT, with no clear differences in behavior. Fig.~\ref{tab:three-images}-\textbf{b} shows NR TX usage by block size and QP, respectively, for the whole CTC. Although NR TX usage is similar for both transforms, larger blocks tend to select NR TX more often with GFT than with SADCT, while the opposite trend holds for smaller blocks. This is more prominent for synthetic content. The same trend is observed at the class level in both RA and LD configurations. The QP-wise analysis shows that GFT is selected more often than SADCT at high QPs.\\
It must be noted that these analyses do not explain why GFT performs worse than SADCT in the given codec implementation despite outperforming it in the experimental setup. GFT is theoretically expected to provide better compression efficiency when the signal follows the assumed AR model. One possible explanation lies in the entropy coding. The experimental setup in \cite{gftdas2026} evaluated first-order entropy, whereas the codec uses context-based entropy coding. The context design and probability models are tuned to 2D DCT and may therefore fit SADCT better than GFT. 
\FloatBarrier
\section{Conclusions}
In this work, the GFTs derived from grid graphs with unit edge weights are integrated as a non-rectangular residual-coding option into the AV1 framework for wedge blocks. The entropy coding scheme for SADCT is also improved. Overall, both methods achieve consistent gains across all classes, particularly in LD. SADCT performs better overall than GFT as an NR TX option to encode wedge residuals. The decoding complexity for GFT is slightly higher. The number of wedge blocks and NR TX usage for both methods are very comparable; however, the bigger block and high QPs are favoured by GFT. Future work will include an improved entropy coding to better exploit the coding potential of GFT. A Grid graph with self-loops on all nodes on the top-left boundary, using weights $\frac{1}{2}$, showed benefit in the experimental setup. This will be explored in the future as well.
\Section{References}
\bibliographystyle{IEEEtran}

\begin{thebibliography}{10}
\providecommand{\url}[1]{#1}
\csname url@samestyle\endcsname
\providecommand{\newblock}{\relax}
\providecommand{\bibinfo}[2]{#2}
\providecommand{\BIBentrySTDinterwordspacing}{\spaceskip=0pt\relax}
\providecommand{\BIBentryALTinterwordstretchfactor}{4}
\providecommand{\BIBentryALTinterwordspacing}{\spaceskip=\fontdimen2\font plus
\BIBentryALTinterwordstretchfactor\fontdimen3\font minus \fontdimen4\font\relax}
\providecommand{\BIBforeignlanguage}[2]{{%
\expandafter\ifx\csname l@#1\endcsname\relax
\typeout{** WARNING: IEEEtran.bst: No hyphenation pattern has been}%
\typeout{** loaded for the language `#1'. Using the pattern for}%
\typeout{** the default language instead.}%
\else
\language=\csname l@#1\endcsname
\fi
#2}}
\providecommand{\BIBdecl}{\relax}
\BIBdecl

\bibitem{ITUTH261}
\BIBentryALTinterwordspacing
\emph{Video codec for audiovisual services at p$\times$64 kbit/s}, ITU-T Rec. H.261, Mar. 1993, accessed 14 Apr 2014. [Online]. Available: \url{http://www.itu.int/rec/T-REC-H.261/en}
\BIBentrySTDinterwordspacing

\bibitem{9363937}
J.~Han, B.~Li, D.~Mukherjee, C.-H. Chiang, A.~Grange, C.~Chen, H.~Su, S.~Parker, S.~Deng, U.~Joshi, Y.~Chen, Y.~Wang, P.~Wilkins, Y.~Xu, and J.~Bankoski, ``{A Technical Overview of {AV1}},'' \emph{Proceedings of the IEEE}, vol. 109, no.~9, pp. 1435--1462, 2021.

\bibitem{9503377}
B.~Bross, Y.-K. Wang, Y.~Ye, S.~Liu, J.~Chen, G.~J. Sullivan, and J.-R. Ohm, ``{Overview of the {Versatile Video Coding (VVC)} Standard and its Applications},'' \emph{IEEE {Trans.~CSVT}}, vol.~31, no.~10, pp. 3736--3764, 2021.

\bibitem{MPEG4}
\BIBentryALTinterwordspacing
\emph{{ISO} 14496-2:2004 ({MPEG}-4): Information technology -- Coding of audio-visual objects -- Part 2: Visual}, ISO/IEC Std. 14\,496-2:2004 (MPEG-4), Sep. 2009. [Online]. Available: \url{http://www.iso.org/iso/home/store/catalogue_tc/catalogue_detail.htm?csnumber=39259}
\BIBentrySTDinterwordspacing

\bibitem{350781}
T.~{Sikora} and B.~{Makai}, ``{Shape-adaptive {DCT} for generic coding of video},'' \emph{IEEE {Trans.~CSVT}}, vol.~5, no.~1, pp. 59--62, Feb 1995.

\bibitem{678616}
P.~{Kauff} and K.~{Schuur}, ``Shape-adaptive {DCT} with block-based {DC} separation and {$\Delta$}{DC} correction,'' \emph{IEEE {Trans.~CSVT}}, vol.~8, no.~3, pp. 237--242, June 1998.

\bibitem{744271}
A.~{Kaup}, ``{Object-based texture coding of moving video in {MPEG}-4},'' \emph{IEEE {Trans.~CSVT}}, vol.~9, no.~1, pp. 5--15, Feb 1999.

\bibitem{Gilge1989}
\BIBentryALTinterwordspacing
M.~Gilge, T.~Engelhardt, and R.~Mehlan, ``{Coding of arbitrarily shaped image segments based on a generalized orthogonal transform},'' \emph{Signal Processing: Image Communication}, vol.~1, no.~2, pp. 153--180, Oct. 1989. [Online]. Available: \url{https://doi.org/10.1016/0923-5965(89)90007-6}
\BIBentrySTDinterwordspacing

\bibitem{344933}
A.~{Kaup} and T.~{Aach}, ``{Segment-oriented coding of textured images based on successive approximation},'' in \emph{Proceedings of ICSIPNN '94. International Conference on Speech, Image Processing and Neural Networks}, April 1994, pp. 197--200 vol.1.

\bibitem{413280}
H.~H. {Chen}, M.~{Reha Civanlar}, and B.~G. {Haskell}, ``{A block transform coder for arbitrarily shaped image segments},'' in \emph{Proceedings of 1st International Conference on Image Processing}, vol.~1, Nov 1994, pp. 85--89 vol.1.

\bibitem{EI1998}
J.~W. {Yi}, S.~J. {Cho}, W.~J. {Kim}, S.~D. {Kim}, and S.~J. {Lee}, ``{A new coding algorithm for arbitrarily shaped image segments},'' \emph{Signal Processing:Image Communication}, vol.~12, p. 231–242, Jun 1998.

\bibitem{894284}
G.~{Shen}, B.~{Zeng}, and {Ming Lei Liou}, ``{Arbitrarily shaped transform coding based on a new padding technique},'' \emph{IEEE {Trans.~CSVT}}, vol.~11, no.~1, pp. 67--79, Jan 2001.

\bibitem{li2000shape}
S.~Li and W.~Li, ``Shape-adaptive discrete wavelet transforms for arbitrarily shaped visual object coding,'' \emph{IEEE Trans.~CSVT}, vol.~10, no.~5, pp. 725--743, 2000.

\bibitem{ortega2022introduction}
A.~Ortega, \emph{{Introduction to graph signal processing}}.\hskip 1em plus 0.5em minus 0.4em\relax Cambridge University Press, 2022.

\bibitem{7025414}
C.~Zhang, D.~Florêncio, and C.~Loop, ``{Point cloud attribute compression with graph transform},'' in \emph{2014 IEEE International Conference on Image Processing (ICIP)}, 2014, pp. 2066--2070.

\bibitem{6975156}
W.~{Hu}, G.~{Cheung}, A.~{Ortega}, and O.~C. {Au}, ``{Multiresolution Graph Fourier Transform for Compression of Piecewise Smooth Images},'' \emph{IEEE Transactions on Image Processing}, vol.~24, no.~1, pp. 419--433, 2015.

\bibitem{7126941}
W.~{Hu}, G.~{Cheung}, and A.~{Ortega}, ``{Intra-Prediction and Generalized Graph Fourier Transform for Image Coding},'' \emph{IEEE Signal Processing Letters}, vol.~22, no.~11, pp. 1913--1917, 2015.

\bibitem{pakiyarajah2025joint}
D.~Pakiyarajah, E.~Pavez, A.~Ortega, D.~Mukherjee, O.~Guleryuz, K.-S. Lu, and K.~K. Sivakumar, ``{Joint Optimization of Primary and Secondary Transforms Using Rate-Distortion Optimized Transform Design},'' 2025.

\bibitem{egilmez2016gbst}
H.~E. Egilmez, Y.-H. Chao, A.~Ortega, B.~Lee, and S.~Yea, ``{GBST: Separable transforms based on line graphs for predictive video coding},'' in \emph{2016 IEEE International Conference on Image Processing (ICIP)}.\hskip 1em plus 0.5em minus 0.4em\relax IEEE, 2016, pp. 2375--2379.

\bibitem{9210162}
H.~E. Egilmez, Y.-H. Chao, and A.~Ortega, ``{Graph-Based Transforms for Video Coding},'' \emph{IEEE Transactions on Image Processing}, vol.~29, pp. 9330--9344, 2020.

\bibitem{9190876}
K.-S. Lu, A.~Ortega, D.~Mukherjee, and Y.~Chen, ``{Perceptually Inspired Weighted MSE Optimization Using Irregularity-Aware Graph Fourier Transform},'' in \emph{2020 IEEE International Conference on Image Processing (ICIP)}, 2020, pp. 3384--3388.

\bibitem{10889896}
S.~F. Menduiña, E.~Pavez, and A.~Ortega, ``{Fast {DCT}+: A Family of Fast Transforms Based on Rank-One Updates of the Path Graph},'' in \emph{ICASSP 2025 - 2025 IEEE International Conference on Acoustics, Speech and Signal Processing (ICASSP)}, 2025, pp. 1--5.

\bibitem{fernandez2025int}
S.~Fern{\'a}ndez-Mendui{\~n}a, E.~Pavez, A.~Ortega, T.-W. Huang, T.~N. Canh, G.-M. Su, and P.~Yin, ``{INT-DTT+: Low-Complexity Data-Dependent Transforms for Video Coding},'' \emph{arXiv preprint arXiv:2511.17867}, 2025.

\bibitem{8456238}
M.~{Bläser}, J.~{Schneider}, J.~{Sauer}, and M.~{Wien}, ``{Geometry-based Partitioning for Predictive Video Coding with Transform Adaptation},'' in \emph{2018 Picture Coding Symposium (PCS)}, June 2018, pp. 134--138.

\bibitem{sadctdas2026}
P.~Das, T.~Classen, J.~Schneider, and M.~Wien, ``{Non-Rectangular Transform Coding in AV1 using Shape-Adaptive DCT},'' \emph{EUVIP}, 2026.

\bibitem{9191301}
P.~Das, N.~Horst, and M.~Wien, ``{Coding Of Non-Rectangular Signals With Block-Based Transforms},'' in \emph{2020 IEEE International Conference on Image Processing (ICIP)}, 2020, pp. 1152--1156.

\bibitem{gftdas2026}
P.~Das, O.~Yueksel, J.~Schneider, T.~Classen, and M.~Wien, ``Graph fourier transforms for non-rectangular residual coding for av1 wedge modes,'' \emph{European Signal Processing Conference}, 2026.

\bibitem{401104}
T.~{Sikora}, S.~{Bauer}, and B.~{Makai}, ``{Efficiency of shape-adaptive 2-{D} transforms for coding of arbitrarily shaped image segments},'' \emph{IEEE {Trans.~CSVT}}, vol.~5, no.~3, pp. 254--258, 1995.

\bibitem{blaser2018adaptive}
M.~Bl{\"a}ser, C.~Rohlfing, Y.~Gao, and M.~Wien, ``{Adaptive coding of non-negative factorization parameters with application to informed source separation},'' in \emph{2018 IEEE International Conference on Acoustics, Speech and Signal Processing (ICASSP)}.\hskip 1em plus 0.5em minus 0.4em\relax IEEE, 2018, pp. 751--755.

\bibitem{AVMcode}
{Alliance for Open Media}, ``The 2nd anchor of {AVM},'' https://gitlab.com/AOMediaCodec/avm/-/tree/research-v2.0.0, Apr. 2023.

\bibitem{AVMcommon}
X.~Zhao, Z.~R. Lei, A.~Norkin, T.~Daede, and A.~Tourapis, ``{AOM} {C}ommon {T}est {C}onditions v3.0.''\hskip 1em plus 0.5em minus 0.4em\relax {A}lliance for {O}pen {M}edia, {C}odec {W}orking {G}roup, {D}ocument: CWG-B075, 2022.

\end{thebibliography}

\end{document}